%% file: main.tex
\documentclass{article}
\usepackage[T1]{fontenc}
\usepackage[utf8]{inputenc}
\usepackage{microtype}
\usepackage{graphicx}
\usepackage[table]{xcolor}
\usepackage{etoolbox,xurl,placeins}
\usepackage{subcaption}
\usepackage{booktabs}
\usepackage[numbers,square]{natbib}
\usepackage[disable]{todonotes}
\usepackage{hyperref}
\usepackage{fancyhdr}

\usepackage{amsmath,amssymb,mathtools,amsthm}
\usepackage{array,tabularx,multirow}
\usepackage{multicol}
\usepackage{tikz}
\usepackage{pgfplots}
\pgfplotsset{compat=1.18}

\usepackage[preprint]{icml_2027_style/icml2027}

\usetikzlibrary{arrows.meta,positioning,fit,backgrounds,calc}
\usepackage[capitalize,noabbrev]{cleveref}
\hypersetup{hidelinks,pdfauthor={Yazan Othman, Yuval Sieradzki, Assaf Schuster}}
\icmltitlerunning{Mocktail2Vec: Speech Pretraining Without Isolated Sources}
\colorlet{Ink}{black}
\colorlet{Accent}{black}
\colorlet{Teacher}{black}
\colorlet{Muted}{black}
\colorlet{Rule}{black}
\colorlet{Pale}{white}
\setcitestyle{numbers,square,citesep={,}}

\newcommand{\pub}{\textsuperscript{$\ast$}}

\DeclareMathOperator*{\argmin}{arg\,min}
\newcolumntype{L}[1]{>{\raggedright\arraybackslash}p{#1}}
\newcolumntype{C}[1]{>{\centering\arraybackslash}p{#1}}

\newcolumntype{Y}{>{\raggedright\arraybackslash}X}
\newcommand{\thead}[1]{{\bfseries\shortstack{#1}}}

\title{Mocktail2Vec: Speech Pretraining Without Isolated Sources}
\date{}

\begin{document}
\twocolumn[\icmltitle{Mocktail2Vec: Speech Pretraining Without Isolated Sources}
\begin{icmlauthorlist}
\icmlauthor{Yazan Othman}{technion}
\icmlauthor{Yuval Sieradzki}{technion}
\icmlauthor{Assaf Schuster}{technion}
\end{icmlauthorlist}
\icmlaffiliation{technion}{Department of Computer Science, Technion -- Israel Institute of Technology, Haifa, Israel}
\icmlcorrespondingauthor{Yazan Othman}{yazan.othman@campus.technion.ac.il}
\vskip .15in]
\printAffiliationsAndNotice{}
\begin{abstract}
Speech pretraining is an active field of research driving progress in speech recognition, speaker identification, speaker diarization and many other speech tasks. In the current literature, the datasets used for pretraining are largely clean, single-speaker recordings. Pretraining for real-world, multi-speaker scenarios is usually done on simulated mixtures built from single-speaker recordings and, crucially, the trained model uses these single-speaker recordings as references during pretraining, a requirement that real multi-speaker recordings cannot meet. We present Mocktail2Vec, which does not require access to single-speaker recordings during training, opening the door to large-scale pretraining on in-the-wild multi-speaker recordings.
Given a masked sum of two observed mixtures, a multi-stream student must produce representations that can be regrouped into an EMA teacher's representations of each observed mixture.
This encourages the model to disentangle concurrent sources without ever seeing them in isolation.
Trained on mixtures only, Mocktail2Vec-M achieves state-of-the-art results on three TS-SUPERB tasks (personalized speech enhancement, personalized voice activity detection and greedy-decoded target-speaker ASR) and on multi-speaker ASR among base-size models, and matches the state of the art on speaker diarization, outperforming large models.
When curated single-speaker recordings are also available, the same objective can use them alongside mixtures: Mocktail2Vec-MS sets a new state of the art on speaker diarization and further improves target-speaker and multi-speaker ASR.
\end{abstract}

\section{Introduction}
Self-supervised learning (SSL) has transformed speech processing in recent years. Learning from large-scale unlabeled data has proven highly effective for many downstream tasks, such as automatic speech recognition (ASR) and speaker recognition. Models such as HuBERT~\citep{hsu2021hubert}, WavLM~\citep{chen2022wavlm} and data2vec~\citep{baevski2022data2vec} have become the backbone of a wide array of speech applications, achieving state-of-the-art (SOTA) results across numerous speech tasks.
However, these models are pretrained predominantly on clean, single-speaker speech, which limits their robustness in multi-speaker and noisy environments. Performance often degrades significantly when speakers overlap, a setting known as the cocktail party problem.

Recent efforts such as Cocktail HuBERT~\citep{fazelzarandi2023cocktail} and SepRQ~\citep{baroudi2026seprq} address this problem by extending SSL to multi-speaker mixtures. They introduce a pseudo-source separation objective, predicting a separate target for each speaker in the mixture. These methods train on synthetic mixtures, and their loss is computed against targets derived from the clean single-speaker recordings used to build each mixture. Real multi-speaker recordings, such as meetings and conversations, provide only the mixture, so these methods cannot be pretrained on them directly.

In contrast to speech pretraining, recent speech separation methods do not require single-speaker audio. Mixture-Invariant Training (MixIT)~\citep{wisdom2020mixit} learns directly from audio mixtures without clean source references. However, MixIT is designed for waveform separation rather than for learning high-level representations, and it does not produce contextualized embeddings that are directly suitable for downstream tasks such as ASR or speaker recognition. Pretraining speech encoders directly on mixtures, without clean references, has received little attention so far (\cref{sec:related:mixture_learning}).

In this work we present Mocktail2Vec, an approach inspired by MixIT~\citep{wisdom2020mixit} and data2vec~2.0~\citep{baevski2023data2vec2}. Like MixIT, our approach sums two observed mixtures into a mixture of mixtures and trains a model to decompose it. However, instead of generating audio, our model produces several embedding streams, which are regrouped into two representations, one for each original mixture. Following data2vec~2.0, the targets for these two representations are computed by a teacher, an exponential moving average (EMA) of the student, which encodes each original mixture separately, while the student sees a masked view of the mixture of mixtures. To our knowledge, this is the first speech SSL method that learns separation-aware, multi-stream representations from speech mixtures without access to single-speaker recordings.
The name reflects this setting: a mocktail recreates a cocktail without its alcohol, and Mocktail2Vec learns to represent cocktail-party speech without its isolated ingredients, the single-speaker recordings.

We evaluate Mocktail2Vec on the SUPERB~\citep{yang2021superb} and TS-SUPERB~\citep{peng2025tssuperb} benchmarks and on multi-speaker ASR following \citet{fazelzarandi2023cocktail}.
Trained on mixtures only, Mocktail2Vec-M achieves state-of-the-art results on personalized speech enhancement, personalized voice activity detection and greedy-decoded target-speaker ASR, and the best multi-speaker ASR among base-size models (9.68\% test cpWER, against 13.7\% published for Cocktail HuBERT BASE).
On Libri2Mix speaker diarization it matches the state of the art (1.89\% DER, against 1.88\%) and outperforms all large models.
These results require no single-speaker recordings at any point, only mixtures, which is what real multi-speaker recordings provide.
Mocktail2Vec therefore opens the door to large-scale pretraining on in-the-wild speech, where clean single-speaker utterances are simply unavailable.

When curated single-speaker recordings are available, Mocktail2Vec can use them in tandem with mixtures, as clean teacher targets within the same objective.
A training distribution can thus be placed on a single-speaker access scale, from mixtures only, through mixed data, to single-speaker recordings only, as in data2vec~2.0 (\cref{sec:method:partial}).
Trained with partial access, Mocktail2Vec-MS sets a new state of the art on speaker diarization (1.59\% DER) and on target-speaker ASR with both decoders, and further improves multi-speaker ASR (8.58\% test cpWER).

Our contributions are:
\begin{itemize}
\item Mocktail2Vec, to our knowledge the first speech SSL method that learns separation-aware, multi-stream representations from speech mixtures without access to single-speaker recordings, with a stream remixing loss in the space of teacher representations (\cref{sec:method}).
\item State-of-the-art results without any single-speaker data: trained on mixtures only, Mocktail2Vec-M is state of the art on three TS-SUPERB tasks and on base-size multi-speaker ASR, and matches the state of the art on speaker diarization, outperforming large models (\cref{sec:results}).
\item Joint training on in-the-wild and curated data: the same objective uses single-speaker recordings when they are available, which sets a new state of the art on speaker diarization and target-speaker ASR (\cref{sec:method:partial,sec:results}).
\end{itemize}

\section{Related Work}
\label{sec:related}

\subsection{Single-Speaker Speech Representation Learning}
\label{sec:related:speech_ssl}
Most speech SSL methods learn contextual representations by predicting
information about masked regions of the input.
wav2vec~2.0 \citep{baevski2020wav2vec} uses a contrastive objective over
quantized targets, and HuBERT \citep{hsu2021hubert} predicts discrete units
obtained through offline clustering.
data2vec \citep{baevski2022data2vec,baevski2023data2vec2} replaces
discrete targets with contextualized representations produced by an
EMA teacher; Mocktail2Vec builds on its second version.
These methods are designed for and pretrained on predominantly
single-speaker speech, and their objectives predict a single target
per frame.
WavLM \citep{chen2022wavlm} exposes the encoder to overlapping speech
by adding an interfering utterance or noise to the input, but its
targets remain those of the primary utterance, so the model is trained
to suppress the interfering speaker rather than represent it.

\subsection{Source-Supervised Methods for Overlapped Speech}
\label{sec:related:source_targets}
Cocktail HuBERT \citep{fazelzarandi2023cocktail} predicts HuBERT units
for each source of a synthetic mixture, using multiple heads and
permutation-invariant training \citep{yu2017permutation}.
SA-WavLM \citep{lin2024sawavlm} conditions extraction on speaker
embeddings and predicts per-speaker pseudo-labels, and SepRQ
\citep{baroudi2026seprq} predicts per-speaker random-projection codes
at several temporal resolutions without masking. All three build their
targets from the isolated utterances used to create the mixture, a
requirement that naturally occurring multi-speaker recordings cannot
meet. Mocktail2Vec also uses multiple output streams and an assignment
search, but its targets are representations of the observed mixtures
rather than of individual speakers.

\subsection{Learning from Mixtures Without Isolated Sources}
\label{sec:related:mixture_learning}
MixIT \citep{wisdom2020mixit} trains a waveform separator on
mixtures of mixtures by regrouping its outputs to reconstruct the
observed mixtures. It targets waveform reconstruction and does not
produce contextualized representations for downstream tasks such as
ASR or diarization.
PixIT \citep{kalda2024pixit} combines MixIT with diarization, but
requires speaker-activity labels during training.
\citet{fonseca2021separated} use a MixIT-trained separator to produce
views for contrastive audio representation learning. This requires
training a separate waveform separator first, and the representation
objective itself does not require the encoder to distinguish sources.
DIP \citep{wang2024dip} pretrains a frontend on unlabeled real and
synthetic speech mixtures, without reference speech, using mixture
predictive coding and mixture invariant coding in a Siamese network.
It is used as a frozen feature extractor for a downstream separator and
encodes the mixture as a single stream, without an objective that
separates its speakers.

Closest to our objective, SSLAM \citep{alex2025sslam} explored latent
regrouping for general audio: the student output on a mixed input is
projected to $K$ vectors and regrouped against the teacher's
representations of the two clips that were mixed, which may themselves
be polyphonic. This variant scored below their final method on audio
tagging and was not adopted; the authors attribute this to source
representations overlapping in latent space and to the number of
partitions growing exponentially with $K$. Mocktail2Vec makes the remixing of output
streams the central pretraining objective for speech and shows that
the resulting encoder transfers to tasks that depend on speaker
identity, timing and content.

\section{Method}
\label{sec:method}

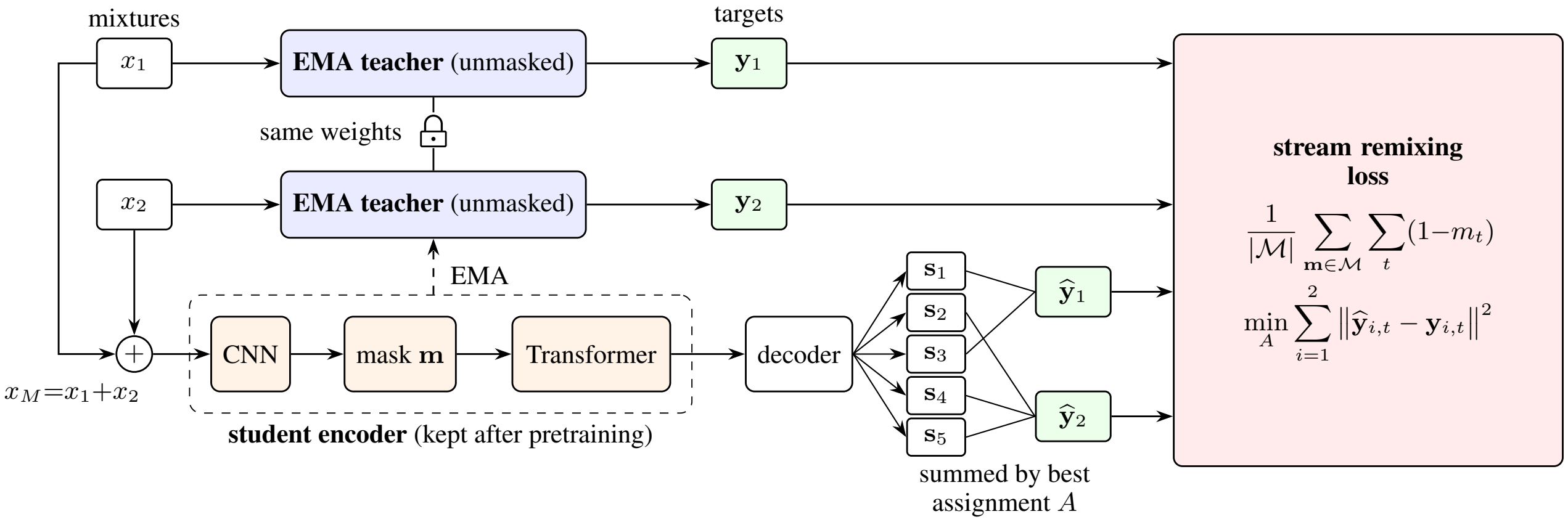
\begin{figure*}[t]
\centering
\resizebox{\textwidth}{!}{\input{fig_body.tex}}
\caption{\textbf{Mocktail2Vec overview.} Two mixtures $x_1$ and
$x_2$ are encoded separately and without
masking by a single EMA teacher, giving targets $\mathbf y_1$ and $\mathbf y_2$. The student
encoder processes the masked mixture of mixtures $x_M = x_1 + x_2$, and a
decoder produces output streams $\mathbf s_1,\dots,\mathbf s_K$. At each masked frame, the streams are regrouped
under the assignment $A$ that best matches the teacher targets (one example
assignment shown). No isolated-source audio is used. Only the student
encoder is kept after pretraining.}
\label{fig:method}
\end{figure*}

Mocktail2Vec learns speech representations from multi-speaker mixtures.
A multi-stream student receives a masked sum of two observed mixtures and must produce streams that, when regrouped, match an EMA teacher's representation of each observed mixture.
The regrouping is done in the embedding space, so no waveform is separated or reconstructed.

\subsection{Setup}
Mocktail2Vec is built on data2vec~2.0.
The student consists of an encoder $f_{\theta}$, a convolutional feature extractor followed by a Transformer, and a lightweight decoder $g_{\theta}$.
The teacher $f_{\psi}$ has the same encoder architecture, and its weights track the student encoder through an exponential moving average, $\psi \leftarrow \tau\psi + (1-\tau)\theta$.

Let $\mathcal{D}$ denote a dataset of speech mixtures.
We randomly select two mixtures $x_1, x_2 \in \mathcal{D}$ and sum them into a mixture of mixtures (MoM), $x_M = x_1 + x_2$.
If one observed mixture is shorter than the other, it is padded with silence to the same length before summing.
We write $N_i$ for the number of speakers in $x_i$ and $N = N_1 + N_2$ for the number of speakers in $x_M$.
The student sees a masked view of $x_M$, and the teacher encodes the unmasked observed mixtures $x_1$ and $x_2$ separately.

\paragraph{Notation.}
A bold lowercase symbol such as $\mathbf a\in\mathbb R^{T\times C}$ denotes a sequence of frame embeddings, and $\mathbf a_t\in\mathbb R^{C}$ its $t$-th row, the embedding of frame $t$.
The stream head, the assignment search and the prediction errors below are computed at each frame separately, so we drop the frame index $t$ whenever a quantity refers to a single frame.

\subsection{Pre-training Objective}
\label{sec:method:objective}

\paragraph{Teacher targets.}
The teacher encoder processes the two observed mixtures $x_1$ and $x_2$ independently to produce contextualized target representations:
\[
\mathbf{y}_1 = f_{\psi}(x_1), \quad \mathbf{y}_2 = f_{\psi}(x_2),
\]
where each $\mathbf{y}_j \in \mathbb{R}^{T \times C}$ is built as in data2vec~2.0 by averaging the outputs of the top $J$ teacher layers for observed mixture $j$.

\paragraph{Student streams.}
For the student, the convolutional feature extractor first encodes $x_M$ into a sequence of $T$ frames.
A mask $\mathbf m\in\{0,1\}^T$ keeps the visible frames ($m_t=1$) and hides the masked ones ($m_t=0$).
As in data2vec~2.0, each input is paired with a set $\mathcal M$ of independently sampled masks, and the teacher targets are shared across them.
Each mask defines a separate masked-prediction task: the Transformer processes only the visible frames, producing the student representation
\[
\mathbf{H} = f_{\theta}(x_M; \mathbf m).
\]
The decoder fills in the masked positions and produces the \emph{pre-separation stream} $\mathbf{z} = g_{\theta}(\mathbf{H}) \in \mathbb{R}^{T \times C}$.
At each frame, a linear stream head $W \in \mathbb{R}^{KC \times C}$ maps $\mathbf{z}$ to $K$ raw streams $\mathbf{o}_{1},\dots,\mathbf{o}_{K} \in \mathbb{R}^{C}$.
We center them across streams, using the mean raw stream $\bar{\mathbf{o}}$, to obtain the residuals
\[
\mathbf{r}_{k} = \mathbf{o}_{k} - \bar{\mathbf{o}},
\qquad
\bar{\mathbf{o}} = \frac{1}{K}\sum_{j=1}^{K} \mathbf{o}_{j},
\]
and the streams $\mathbf{s}_{k} = \mathbf{z} + \mathbf{r}_{k}$, for $k = 1,\dots,K$.
We set $K$ to the maximum number of speakers in a mixture of mixtures (\cref{sec:setup}). Since $\sum_k \mathbf{r}_{k} = \mathbf{0}$, the mean of the streams is exactly $\mathbf{z}$, and each residual measures a stream's deviation from this mean.

\paragraph{Assignment search.}
We apply MixIT's remixing idea to the teacher's representations: we search for the grouping of the student streams that best reconstructs the two teacher representations $\mathbf{y}_1$ and $\mathbf{y}_2$.
For $N\geq 2$, a candidate assignment $\mathbf{A}$ selects $N$ of the $K$ streams and partitions them into two ordered groups $\mathcal{G}_1$ and $\mathcal{G}_2$, one for each teacher target. We consider all such partitions except those with an empty group, and let $\mathcal A_N$ denote this set. Constructing it uses the total count $N$ alone (see \cref{sec:limitations}).

We implemented the search at two granularities.
An \emph{utterance-level} assignment, as in MixIT, applies one grouping to all masked frames of a mask, so each stream stays in the same group throughout; this takes one assignment per mask, $|\mathcal M|$ per input.
A \emph{frame-level} assignment chooses the grouping independently at each masked frame, so different frames may group the streams differently; this takes one assignment per masked frame, $\sum_{\mathbf m\in\mathcal M}\sum_{t}(1-m_t)$ per input.
Visible frames receive no loss, so they need no assignment.
All reported models use the frame-level assignment; \cref{sec:ablations} discusses this choice.

\paragraph{Common and differential modes.}
For a candidate $\mathbf A$, let $\mathbf g_{i}(\mathbf A)=\frac{1}{|\mathcal G_i|}\sum_{k\in\mathcal G_i}\mathbf r_{k}$ be the mean residual in group $i$, and write $\mathbf c(\mathbf A)=\tfrac12(\mathbf g_1+\mathbf g_2)$ and $\mathbf d(\mathbf A)=\tfrac12(\mathbf g_1-\mathbf g_2)$ for the common and differential modes of the two groups, and $\boldsymbol\mu=\tfrac12(\mathbf y_1+\mathbf y_2)$ and $\boldsymbol\delta=\tfrac12(\mathbf y_1-\mathbf y_2)$ for those of the two teacher targets.
Predicting each target by the mean of its group's streams, $\hat{\mathbf y}^{\text{mean}}_i(\mathbf A)=\mathbf z+\mathbf g_i(\mathbf A)$, gives the squared error
\[
\sum_{i=1}^{2}\|\hat{\mathbf y}^{\text{mean}}_i(\mathbf A)-\mathbf y_i\|_2^2 = 2\|\mathbf z+\mathbf c(\mathbf A)-\boldsymbol\mu\|_2^2+2\|\mathbf d(\mathbf A)-\boldsymbol\delta\|_2^2 .
\]
Its common-mode term constrains only the sum $\mathbf z+\mathbf c(\mathbf A)$: shifting $\mathbf z$ by any vector and $\mathbf c(\mathbf A)$ by its negative leaves the error unchanged, so the loss does not tie the pre-separation stream to the teacher midpoint.
We therefore drop $\mathbf c(\mathbf A)$ and predict $\hat{\mathbf y}_{1,2}(\mathbf A)=\mathbf z\pm\mathbf d(\mathbf A)$, whose midpoint is always $\mathbf z$.
The pre-separation stream then carries the common mode and the residuals only the difference, and the error becomes
\[
e(\mathbf A)=\sum_{i=1}^{2}\|\hat{\mathbf y}_i(\mathbf A)-\mathbf y_i\|_2^2
=2\|\mathbf z-\boldsymbol\mu\|_2^2+2\|\mathbf d(\mathbf A)-\boldsymbol\delta\|_2^2 .
\]

\paragraph{Stream remixing loss.}
Only the second term depends on the assignment.
With the frame-level assignment, each masked frame $t$ of a mask $\mathbf m$ uses $\mathbf A^\star_t\in\argmin_{\mathbf A\in\mathcal A_N}e_t(\mathbf A)$, where $e_t(\mathbf A)$ is the error $e(\mathbf A)$ at frame $t$, computed from the student output for mask $\mathbf m$.
The loss sums the minimum errors over the masked frames of each mask and averages over masks:
\[
\mathcal L_{\text{remix}} = \frac{\alpha}{|\mathcal M|}\sum_{\mathbf m\in\mathcal M}\,\sum_{t=1}^{T}(1-m_t)\,\min_{\mathbf A\in\mathcal A_N} e_t(\mathbf A).
\]
We call $\mathcal L_{\text{remix}}$ the \emph{stream remixing loss}. Here $\alpha$ is the reconstruction loss scale, which defaults to $1/\sqrt C$ for width $C$. The mean raw stream $\bar{\mathbf o}$ appears in both group means and cancels in $\mathbf d(\mathbf A)$. An unselected raw stream therefore receives zero direct gradient from this frame's reconstruction loss.

Trained on mixtures only, Mocktail2Vec-M achieves state-of-the-art results on several speaker-related tasks and matches the state of the art on speaker diarization (\cref{sec:results}).
We also experiment with an auxiliary angular-margin loss on the residuals; it is defined in \cref{app:arcface} and compared in \cref{sec:ablations}.

\subsection{Access to Single-Speaker Recordings}
\label{sec:method:partial}
While Mocktail2Vec needs only mixtures, it can also use single-speaker recordings when they are available.
An observed mixture may then contain a single speaker ($N_i=1$), and its teacher target is the representation of a clean source.
The student must reconstruct this clean representation from the mixture of mixtures, a more direct target for telling speakers apart than the representation of a mixture, so we expect access to single-speaker recordings to improve the learned representations.
The share of examples with a single-speaker teacher target places a training distribution on a \emph{single-speaker access scale}, from mixture-only training, where no target is a single speaker, to single-speaker pretraining, where every target is.
This single-speaker data access further improves speaker diarization, target-speaker ASR, and multi-speaker ASR, over the mixture-only model (\cref{sec:results}).

For $N\geq2$, the assignment search of \cref{sec:method:objective} applies unchanged.
When an example contains a single speaker in total ($N=1$), the second observed mixture is silent, and only the active side passes through the teacher and supplies a target $\mathbf y$.
The winning stream at each masked frame is then
\[
k^\star \in \argmin_{k\in\{1,\ldots,K\}}
    \|\mathbf z+\mathbf r_{k}-\mathbf y\|_2^2 ,
\]
and, before applying the common reconstruction scale $\alpha$, the loss at each masked frame is
\[
\begin{aligned}
\ell^{(1)}={}& 2\|\mathbf z-\mathbf y\|_2^2 \\
 &+\|\operatorname{stopgrad}(\mathbf z)
          +\mathbf r_{k^\star}-\mathbf y\|_2^2 .
\end{aligned}
\]
The first term trains the pre-separation stream directly. The second trains the selected residual against the active target, holding the explicit center term fixed. With a single prototype, the angular-margin softmax (\cref{app:arcface}) contributes zero loss and zero gradient.

After pretraining, we retain the student encoder $f_\theta$. Frozen-encoder tasks use a learnable weighted sum of its layer outputs. For multi-speaker ASR, we fine-tune the Transformer and attach two CTC heads to its final layer.

\section{Experiments}
\label{sec:setup}

\paragraph{Pretraining.}
Our main model, \textbf{Mocktail2Vec-M}, is pretrained exclusively on mixtures: no isolated source is used as an input or target.
At each training step, we construct two observed mixtures on the fly from LibriSpeech utterances \citep{panayotov2015librispeech} and sum them into the student input $x_M$.
Under this \emph{M distribution}, the total number of speakers $N$ is sampled uniformly from $\{4,5\}$, and $x_M$ is formed from two two-speaker mixtures for $N=4$, or a two-speaker mixture and a three-speaker mixture for $N=5$.
Thus, each teacher input contains at least two speakers, while the student input contains four or five distinct speakers.
The student produces $K=5$ streams and is trained with the stream remixing loss alone.
With probability 0.5, we add background noise to the student input $x_M$ only; the teacher inputs are left unchanged.
The noise is sampled from the MUSAN noise subset or the WHAM! training split and scaled to a signal-to-noise ratio (SNR) of 10--15~dB relative to the unaugmented $x_M$.
The encoder has 12 Transformer blocks of width 768 and is trained for 400k updates on 4 GPUs.
Each update processes 16M audio samples (about 1{,}000\,s at 16\,kHz) of observed mixtures, 2M per GPU with gradient accumulation of 2; each input is then cloned with 8 masks.
Targets average the top $J{=}8$ teacher layers, the mask probability is 0.5, and the EMA decay is annealed from 0.999 to 0.99999 over the first 75k updates.

\paragraph{Single-speaker access.}
\textbf{Mocktail2Vec-MS} uses the same recipe with the \emph{MS distribution}, which adds single-speaker recordings (\cref{sec:method:partial}).
It samples $N$ uniformly from $\{1,\ldots,5\}$ and splits the speakers into $a$ and $N-a$, with $a$ uniform in $\{1,\ldots,\lfloor N/2\rfloor\}$; for $N=1$, the second observed mixture is silent.
In expectation, 80\% of MS examples thus have a single-speaker teacher target (all with $N\leq3$ and half with $N\in\{4,5\}$).

\subsection{SUPERB}
\label{sec:setup:superb}
Following SUPERB \citep{yang2021superb} and SUPERB-SG \citep{tsai2022superbsg}, we freeze the pretrained encoder and train a task-specific downstream model on a learnable weighted sum of its layers. We evaluate speaker diarization (SD) on 16\,kHz Libri2Mix \textit{max\_mix\_both}, speech separation (SS) on 16\,kHz Libri2Mix \textit{min\_mix\_clean}, and speech enhancement (SE) on VoiceBank--DEMAND, and report diarization error rate (DER) for SD, scale-invariant signal-to-distortion ratio improvement (SI-SDRi) for SS, and PESQ and STOI for SE. We also evaluate automatic speaker verification (ASV), a single-speaker SUPERB task, on VoxCeleb1 and report equal error rate (EER).

The TS-SUPERB tasks \citep{peng2025tssuperb} additionally condition the downstream model on an enrollment utterance from the target speaker. We report SI-SDRi and STOI for target speech extraction (TSE) and personalized speech enhancement (PSE), mean average precision (mAP) for personalized voice activity detection (PVAD), and word error rate (WER) for target-speaker ASR (TS-ASR) with greedy and 4-gram language model (LM) decoding.

\subsection{Multi-Speaker ASR}
\label{sec:setup:msasr}
Following the two-speaker setup of Cocktail HuBERT (C-HuBERT) \citep{fazelzarandi2023cocktail}, we fine-tune the encoder for multi-speaker ASR (MS-ASR) on the \textit{train-100} split of 16\,kHz Libri2Mix (\textit{max\_mix\_clean}), with the convolutional feature extractor frozen. Two randomly initialized linear heads on the final layer predict characters for the two speakers, and the model is trained with permutation-invariant CTC \citep{graves2006ctc,yu2017recognizing}. We report corpus-level concatenated minimum-permutation WER (cpWER). We decode with beam size 500 and the LibriSpeech 4-gram LM \citep{panayotov2015librispeech}, with LM weights tuned on the development set. Within each run, we select the checkpoint by greedy development cpWER, and across runs by LM-decoded development cpWER.

\subsection{Baselines}
\label{sec:setup:baselines}
We compare with three groups of base-size models: generic speech SSL encoders (wav2vec~2.0 \citep{baevski2020wav2vec}, HuBERT \citep{hsu2021hubert}, WavLM \citep{chen2022wavlm} and data2vec~2.0 \citep{baevski2023data2vec2}); methods that use isolated sources during pretraining (C-HuBERT, SA-WavLM \citep{lin2024sawavlm} and SepRQ \citep{baroudi2026seprq}); and DIP \citep{wang2024dip}, which, like Mocktail2Vec-M, learns from mixtures only. Large models are listed where results are available. Unless stated otherwise, baseline results are taken from the respective papers and benchmark reports \citep{peng2025tssuperb}.

\section{Results}
\label{sec:results}

\subsection{Comparison with Base-Size Models}
\label{sec:results:sota}
\Cref{tab:main} compares our models with all base-size models on SUPERB and TS-SUPERB, and \cref{tab:msasr,tab:asv} give multi-speaker ASR and speaker verification.

\begin{table*}[t]
\centering
\caption{\textbf{SUPERB (left) and TS-SUPERB (right) results with frozen encoders.} All models are base-size; each block lists the models with results on that benchmark. SI-SDRi is in dB; DER, STOI, mAP and WER are percentages. Bold marks the best value in each column. \pub\,Evaluated by us. $^\dagger$Uses WavLM BASE initialization and oracle target-speaker embeddings at inference.}
\label{tab:main}
\begingroup
\fontsize{8.5}{10.5}\selectfont
\setlength{\tabcolsep}{0pt}
\renewcommand{\arraystretch}{1.06}
\begin{minipage}[t]{0.44\textwidth}
\begin{tabular*}{\linewidth}[t]{@{\extracolsep{\fill}}lcccc@{}}
\toprule
 & \bfseries SD & \bfseries SS & \multicolumn{2}{c}{\bfseries SE} \\
\cmidrule(lr){2-2}\cmidrule(lr){3-3}\cmidrule(l){4-5}
\thead{Model} & \thead{DER$\downarrow$} & \thead{SI-SDRi$\uparrow$} & \thead{PESQ$\uparrow$} & \thead{STOI$\uparrow$} \\
\midrule
wav2vec~2.0 & 6.08 & 9.77 & 2.55 & 93.9 \\
HuBERT & 5.88 & 9.36 & 2.58 & 93.9 \\
data2vec~2.0\pub & 5.62 & 9.84 & 2.51 & 93.9 \\
WavLM & 4.55 & 10.37 & 2.58 & 94.0 \\
WavLM+ & 3.50 & 10.85 & 2.63 & 94.3 \\
C-HuBERT & 2.77 & 11.08 & 2.63 & 94.0 \\
SA-WavLM$^\dagger$ & 1.88 & 11.13 & 2.62 & 94.18 \\
SepRQ & 2.08 & \textbf{12.10} & \textbf{2.67} & \textbf{94.4} \\
DIP & 3.02 & 11.06 & 2.54 & 93.9 \\
\midrule
\textbf{Mocktail2Vec-M} & 1.89 & 11.16 & 2.58 & 94.06 \\
\textbf{Mocktail2Vec-MS} & \textbf{1.59} & 11.17 & 2.59 & 94.04 \\
\bottomrule
\end{tabular*}
\end{minipage}\hfill
\begin{minipage}[t]{0.52\textwidth}
\begin{tabular*}{\linewidth}[t]{@{\extracolsep{\fill}}lccccc@{}}
\toprule
 & \bfseries TSE & \bfseries PSE & \bfseries PVAD & \multicolumn{2}{c}{\bfseries TS-ASR} \\
\cmidrule(lr){2-2}\cmidrule(lr){3-3}\cmidrule(lr){4-4}\cmidrule(l){5-6}
\thead{Model} & \thead{SI-SDRi$\uparrow$} & \thead{SI-SDRi$\uparrow$} & \thead{mAP$\uparrow$} & \thead{Greedy$\downarrow$} & \thead{LM$\downarrow$} \\
\midrule
HuBERT & 9.64 & 8.61 & 94.60 & 36.86 & 30.52 \\
data2vec~2.0\pub & 10.11 & 10.49 & 95.00 & 36.19 & 34.91 \\
WavLM & 10.26 & 9.65 & 94.40 & 27.82 & 22.68 \\
WavLM+ & 10.69 & 10.01 & 95.00 & 24.75 & 20.06 \\
SepRQ & \textbf{12.53} & 11.18 & 96.61 & 22.26 & 16.78 \\
DIP & 11.06 & 11.61 & 97.00 & 20.48 & 21.98 \\
\midrule
\textbf{Mocktail2Vec-M} & 12.01 & \textbf{12.74} & 97.66 & 18.13 & 18.20 \\
\textbf{Mocktail2Vec-MS} & 11.77 & 12.46 & \textbf{97.74} & \textbf{15.26} & \textbf{15.86} \\
\bottomrule
\end{tabular*}
\end{minipage}
\endgroup
\end{table*}

\begin{table}[t]
\centering
\caption{\textbf{Multi-speaker ASR on Libri2Mix with 4-gram LM decoding.} Scores are cpWER percentages ($\downarrow$). All models are base-size and pretrained on LibriSpeech 960\,h. Bold marks the best value. \pub\,Fine-tuned in our pipeline; other baseline results are as reported by C-HuBERT \citep{fazelzarandi2023cocktail}.}
\label{tab:msasr}
\begingroup
\fontsize{8.5}{10.5}\selectfont
\setlength{\tabcolsep}{0pt}
\renewcommand{\arraystretch}{1.1}
\begin{tabular*}{\columnwidth}{@{\extracolsep{\fill}}lcc@{}}
\toprule
\thead{Model} & \thead{dev$\downarrow$} & \thead{test$\downarrow$} \\
\midrule
HuBERT & 35.8 & 37.2 \\
data2vec~2.0\pub & 21.78 & 21.70 \\
C-HuBERT & 12.7 & 13.7 \\
\textbf{Mocktail2Vec-M} & 9.22 & 9.68 \\
\textbf{Mocktail2Vec-MS} & \textbf{8.36} & \textbf{8.58} \\
\bottomrule
\end{tabular*}
\endgroup
\end{table}

\begin{table}[t]
\centering
\caption{\textbf{Speaker verification (SUPERB ASV) with frozen encoders.} EER on VoxCeleb1 in percent ($\downarrow$). All models are base-size. Bold marks the best value. All results follow the SUPERB protocol \citep{yang2021superb}.}
\label{tab:asv}
\begingroup
\fontsize{8.5}{10.5}\selectfont
\setlength{\tabcolsep}{0pt}
\renewcommand{\arraystretch}{1.06}
\begin{tabular*}{\columnwidth}{@{\extracolsep{\fill}}lllc@{}}
\toprule
\thead{Model} & \thead{Params} & \thead{Data} & \thead{EER$\downarrow$} \\
\midrule
wav2vec~2.0 BASE & 95.04M & LS 960\,h & 6.02 \\
HuBERT BASE & 94.68M & LS 960\,h & 5.11 \\
data2vec~2.0 BASE & 93.78M & LS 960\,h & 5.59 \\
WavLM BASE & 94.70M & LS 960\,h & 4.69 \\
WavLM BASE+ & 94.70M & Mix 94k\,h & \textbf{4.07} \\
\textbf{Mocktail2Vec-M} & 96.74M & LS 960\,h & 5.10 \\
\textbf{Mocktail2Vec-MS} & 96.74M & LS 960\,h & 5.17 \\
\bottomrule
\end{tabular*}
\endgroup
\end{table}
\paragraph{State of the art without single-speaker data.}
Trained on mixtures only, Mocktail2Vec-M achieves state-of-the-art results on three of the four TS-SUPERB tasks (\cref{tab:main}): personalized speech enhancement (12.74\,dB SI-SDRi, against 11.61\,dB for the best baseline), personalized voice activity detection (97.66\% mAP, against 97.00\%) and greedy-decoded target-speaker ASR (18.13\% WER, against 20.48\%).
It outperforms DIP, the other mixture-only method, on every SUPERB and TS-SUPERB metric, and outperforms all generic base-size SSL models on speech separation and target speech extraction, including WavLM BASE+, which is pretrained on about 100 times more data.

\paragraph{Speaker diarization.}
Mocktail2Vec-M reaches 1.89\% DER (\cref{tab:main}), matching the best published base-size result (SA-WavLM, 1.88\%, which uses oracle target-speaker embeddings at inference) and outperforming every large model, including C-HuBERT LARGE (2.65\%)~\citep{fazelzarandi2023cocktail}, WavLM LARGE (3.24\%) and HuBERT LARGE (5.75\%)~\citep{chen2022wavlm}.
With access to single-speaker recordings, Mocktail2Vec-MS sets a new state of the art at 1.59\% DER, a 15\% relative reduction.

\paragraph{Multi-speaker ASR.}
Mocktail2Vec-M reaches 9.68\% test cpWER (\cref{tab:msasr}), a 29\% relative reduction over C-HuBERT BASE (13.7\%) and 55\% over data2vec~2.0 fine-tuned in our pipeline (21.70\%), and Mocktail2Vec-MS lowers it further to 8.58\%.

\paragraph{With single-speaker recordings.}
With access to single-speaker recordings, Mocktail2Vec-MS sets a new state of the art on target-speaker ASR with both greedy (15.26\%) and LM decoding (15.86\%, against 16.78\% for SepRQ) and on personalized voice activity detection (97.74\% mAP), in addition to diarization (\cref{tab:main}).

\paragraph{Speaker verification.}
On speaker verification, a single-speaker task, Mocktail2Vec-M reaches 5.10\% EER (\cref{tab:asv}), on par with HuBERT BASE (5.11\%) and better than its data2vec~2.0 backbone (5.59\%).
Pretraining on mixtures alone therefore retains the speaker information needed on single-speaker speech.

\subsection{The Single-Speaker Access Scale}
\label{sec:results:scale}
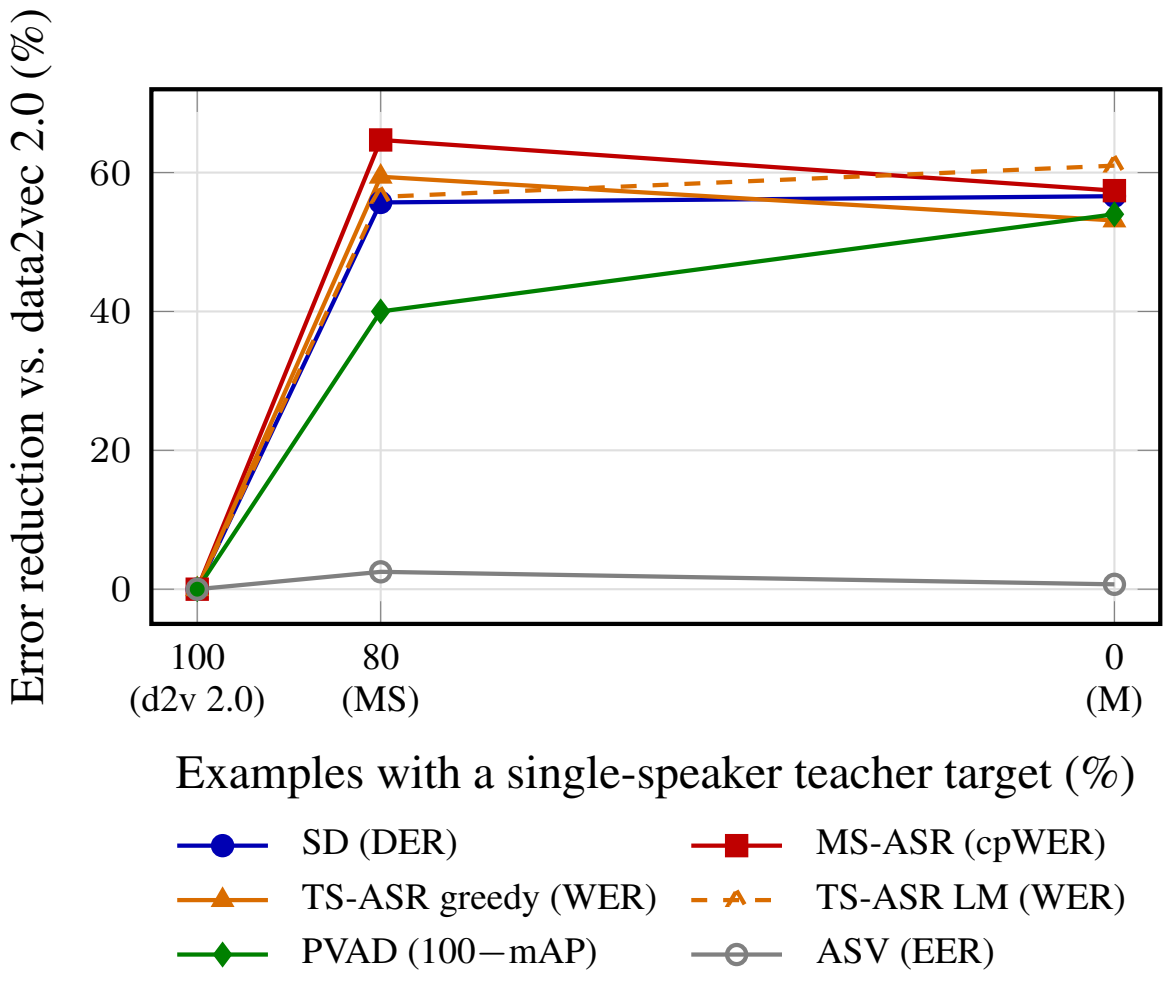
\begin{figure}[t]
\centering
\begin{tikzpicture}
\begin{axis}[
  width=\columnwidth, height=0.62\columnwidth,
  xlabel={Examples with a single-speaker teacher target (\%)},
  ylabel={Error reduction vs.\ data2vec~2.0 (\%)},
  xmin=-5, xmax=105, ymin=-5, ymax=72, x dir=reverse,
  xtick={0,80,100}, xticklabels={0\\(M),80\\(MS),100\\(d2v~2.0)},
  xticklabel style={align=center,font=\scriptsize},
  yticklabel style={font=\scriptsize}, label style={font=\footnotesize},
  legend style={font=\scriptsize,at={(0.5,-0.34)},anchor=north,draw=none,column sep=4pt}, legend columns=2,
  legend cell align=left, grid=major, grid style={gray!25},
  mark size=1.8pt, line width=0.8pt,
]
\addplot[color=blue!70!black,mark=*] coordinates {(0,56.6) (80,55.7) (100,0)}; \addlegendentry{SD (DER)}
\addplot[color=red!75!black,mark=square*] coordinates {(0,57.4) (80,64.7) (100,0)}; \addlegendentry{MS-ASR (cpWER)}
\addplot[color=orange!85!black,mark=triangle*] coordinates {(0,53.1) (80,59.4) (100,0)}; \addlegendentry{TS-ASR greedy (WER)}
\addplot[color=orange!85!black,dashed,mark=triangle] coordinates {(0,61.0) (80,56.5) (100,0)}; \addlegendentry{TS-ASR LM (WER)}
\addplot[color=green!50!black,mark=diamond*] coordinates {(0,54.0) (80,40.0) (100,0)}; \addlegendentry{PVAD (100$-$mAP)}
\addplot[color=gray,mark=o] coordinates {(0,0.7) (80,2.5) (100,0)}; \addlegendentry{ASV (EER)}
\end{axis}
\end{tikzpicture}
\caption{\textbf{The single-speaker access scale.} Relative error reduction of our variants pretrained without noise augmentation, M MixIT (M) and MS MixIT (MS), over data2vec~2.0 (d2v~2.0), which is pretrained on single-speaker recordings only. Training on mixtures (0\%) already brings most of the gain on the multi-speaker tasks.}
\label{fig:scale}
\end{figure}

\Cref{fig:scale} places our models on the single-speaker access scale (\cref{sec:method:partial}), with data2vec~2.0, our backbone, at its single-speaker end.
Because data2vec~2.0 is pretrained without noise augmentation, this comparison uses our variants pretrained without it: M MixIT (0\% single-speaker targets) and MS MixIT (80\%); the main models, which add student-side noise, are compared with all baselines above.
Both of our variants reduce the errors of data2vec~2.0 by 40--65\% on every multi-speaker task, and most of this gain is already reached with mixtures only; partial access adds to it on multi-speaker ASR and greedy-decoded target-speaker ASR.

\begin{table*}[t]
\centering
\caption{\textbf{Best pretraining variant per task, next to the main models.} The last row gives the best result among the eight variants of \cref{tab:ablations} (\cref{app:ablations}) and, below it, the variant: its distribution (M or MS), +A for the angular-margin loss and +N for student-side noise. M+N is Mocktail2Vec-M. MS-ASR is the test cpWER. SI-SDRi is in dB; DER, STOI, mAP, WER, cpWER and EER are percentages.}
\label{tab:ablbest}
\begingroup
\fontsize{8.5}{10.5}\selectfont
\setlength{\tabcolsep}{0pt}
\renewcommand{\arraystretch}{1.06}
\newcommand{\vname}[1]{{\scriptsize\itshape #1}}
\begin{tabular*}{\textwidth}{@{\extracolsep{\fill}}lccccccccccc@{}}
\toprule
 & \bfseries SD & \bfseries SS & \multicolumn{2}{c}{\bfseries SE} & \bfseries TSE & \bfseries PSE & \bfseries PVAD & \multicolumn{2}{c}{\bfseries TS-ASR} & \bfseries MS-ASR & \bfseries ASV \\
\cmidrule(lr){2-2}\cmidrule(lr){3-3}\cmidrule(lr){4-5}\cmidrule(lr){6-6}\cmidrule(lr){7-7}\cmidrule(lr){8-8}\cmidrule(lr){9-10}\cmidrule(lr){11-11}\cmidrule(l){12-12}
\thead{Model} & \thead{DER$\downarrow$} & \thead{SI-SDRi$\uparrow$} & \thead{PESQ$\uparrow$} & \thead{STOI$\uparrow$} & \thead{SI-SDRi$\uparrow$} & \thead{SI-SDRi$\uparrow$} & \thead{mAP$\uparrow$} & \thead{Greedy$\downarrow$} & \thead{LM$\downarrow$} & \thead{cpWER$\downarrow$} & \thead{EER$\downarrow$} \\
\midrule
\textbf{Mocktail2Vec-M} & 1.89 & 11.16 & 2.58 & 94.06 & 12.01 & 12.74 & 97.66 & 18.13 & 18.20 & 9.68 & 5.10 \\
\textbf{Mocktail2Vec-MS} & 1.59 & 11.17 & 2.59 & 94.04 & 11.77 & 12.46 & 97.74 & 15.26 & 15.86 & 8.58 & 5.17 \\
\midrule
Best variant & 1.54 & 11.48 & 2.62 & 94.24 & 12.01 & 12.76 & 98.38 & 13.85 & 13.62 & 7.66 & 5.07 \\
 & \vname{MS+A+N} & \vname{M+A+N} & \vname{MS+A+N} & \vname{M+A+N} & \vname{M+N} & \vname{M+A+N} & \vname{MS+A+N} & \vname{MS+A} & \vname{M} & \vname{MS} & \vname{MS+A+N} \\
\bottomrule
\end{tabular*}
\endgroup
\end{table*}

\section{Ablation Studies}
\label{sec:ablations}

We cross the two speaker distributions, M (mixtures only) and MS (mixtures and single-speaker recordings, \cref{sec:setup}), with two pretraining choices: an auxiliary angular-margin loss and student-side noise augmentation.
\Cref{tab:ablbest} gives the best variant for each task, and \cref{app:ablations} gives the complete results.
The distributions are compared along the single-speaker access scale in \cref{sec:results}.

\paragraph{Assignment granularity.}
The utterance-level and frame-level assignments are defined in \cref{sec:method:objective}.
The utterance-level assignment keeps each stream in the same group throughout, and is the more natural choice if the streams are to behave like separated sources; yet all reported models use the frame-level assignment.

\paragraph{Noise augmentation.}
Student-side noise lowers the diarization error for both distributions (M: 2.44\% to 1.89\%; MS: 2.49\% to 1.59\% DER), improves personalized speech enhancement and lowers the speaker verification EER; for MS, it also raises PVAD mAP from 97.00\% to 97.74\%.
It comes at a cost in target-speaker and multi-speaker ASR (test cpWER, M: 9.25\% to 9.68\%; MS: 7.66\% to 8.58\%).
Both main models use it; its settings (SNR range, probability) are not tuned.

\paragraph{Angular-margin loss.}
The stream remixing loss constrains each group only through its mean, so the streams within a group can coincide.
An auxiliary ArcFace-style angular-margin loss on the residuals pushes them apart (\cref{app:arcface}).
With noise, it lowers the diarization error further (M: 1.77\%; MS: 1.54\% DER) and improves speech separation (M: 11.48\,dB SI-SDRi), but raises the multi-speaker ASR error (M: 11.99\%; MS: 9.81\% test cpWER), so the main models do not use it.

\paragraph{Task-specific tuning.}
No variant is best on every task: the best variant per task (\cref{tab:ablbest}) is spread over six of the eight variants.
The pretraining distribution, the auxiliary loss and noise can therefore be chosen for a target task; for example, MS ArcFace + Noise reaches 1.54\% DER and 98.38\% PVAD mAP, and M MixIT 13.62\% LM-decoded TS-ASR WER.

\section{Discussion}
\label{sec:discussion}
\paragraph{Mixtures only versus partial access.}
Mocktail2Vec-M outperforms Mocktail2Vec-MS on target speech extraction and personalized speech enhancement, although it never sees a single-speaker recording, while Mocktail2Vec-MS is better on diarization and on target-speaker and multi-speaker ASR (\cref{tab:main,tab:msasr}).
A possible explanation, which we have not tested, lies in the type of teacher target.
A single-speaker target is a clean-speech representation, like the targets data2vec~2.0 learns from, and reconstructing it favors the content and timing of one speaker, which ASR and diarization depend on.
A mixture target instead retains the acoustic detail of every speaker in the mixture, which may better serve tasks that reconstruct a waveform, such as target speech extraction and personalized speech enhancement.

\paragraph{Noise helps diarization but costs ASR.}
Student-side noise lowers the diarization error and raises the ASR error for both main models (\cref{sec:ablations}).
We did not tune the noise settings (SNR range and probability), and we expect the ASR cost to come from these untuned settings rather than from noise itself: with the angular-margin loss on M, noise lowers the multi-speaker ASR error instead (13.72\% to 11.99\% test cpWER; \cref{tab:ablations}).
We therefore expect that a better choice of noise settings and other pretraining hyperparameters can keep the diarization gain while also lowering the ASR error.

\paragraph{Frame-level assignment.}
All reported models choose the assignment independently at each masked frame, although an utterance-level assignment is the natural choice if the streams are to behave like separated sources.
A possible reason, still to be tested, is that the masked prediction task does not require temporally consistent streams, and that the frame-level loss is an easier, lower-variance target.

\section{Limitations}
\label{sec:limitations}
The assignment search uses the total number of speakers $N$ in the mixture of mixtures, which is known for simulated data but not for real recordings; a search over all partitions of the $K$ streams could remove this requirement, and we leave its evaluation to future work. The number of streams, $K=5$, also caps the number of speakers in a mixture of mixtures. All pretraining and evaluation data in this version are derived from LibriSpeech, so the claim that the method opens the door to pretraining on real multi-speaker recordings rests on its design, not yet on experiments with such recordings. We report base-size models only, and the noise augmentation settings are not tuned.

\section{Conclusion}
\label{sec:conclusion}
We presented Mocktail2Vec, a self-supervised speech pretraining method that learns from multi-speaker mixtures without access to single-speaker recordings. Trained on mixtures only, Mocktail2Vec-M achieves state-of-the-art results on three TS-SUPERB tasks and on base-size multi-speaker ASR, and matches the state of the art on speaker diarization, opening the door to large-scale pretraining on in-the-wild speech. When curated single-speaker recordings are also available, Mocktail2Vec-MS uses them in tandem with mixtures and sets a new state of the art on speaker diarization and target-speaker ASR. Along the single-speaker access scale, most of the gain over data2vec~2.0 on multi-speaker tasks is already reached with mixtures only. Future work includes pretraining on real multi-speaker recordings, such as meetings, and scaling to larger models.

\FloatBarrier
\clearpage
\bibliographystyle{unsrtnat} 
\bibliography{references}

\appendix
\section{Auxiliary Angular-Margin Loss}
\label{app:arcface}
$\mathcal{L}_{\text{remix}}$ constrains each group only through its mean, so the streams inside a group are free to be identical. We therefore optionally add an angular-margin softmax term \citep{deng2019arcface} that operates on the residuals.
The teacher carries an EMA copy of the stream head, which we apply to $\mathbf{y}_1$ and $\mathbf{y}_2$ and center in the same way, giving $K$ teacher residuals $\boldsymbol{\rho}^{(i)}_{1},\dots,\boldsymbol{\rho}^{(i)}_{K}$ for each observed mixture $i$. All vectors below are unit-normalized, and $\cos(\cdot,\cdot)$ denotes cosine similarity.

At each masked frame $t$, let $\mathcal G_{1}$ and $\mathcal G_{2}$ be the groups selected by $\mathbf A^\star_t$. For $\mathcal G_{i}=\{k_1,\dots,k_{n_i}\}$, we choose $n_i$ of the $K$ teacher residuals of $x_i$ as its prototypes through the injective map
\[
\sigma_{i} = \arg\max_{\sigma:\,\{1,\dots,n_i\} \hookrightarrow \{1,\dots,K\}} \ \sum_{j=1}^{n_i} \cos\!\big(\mathbf{r}_{k_j},\, \boldsymbol{\rho}^{(i)}_{\sigma(j)}\big).
\]
This gives each selected student stream $k_j\in\mathcal G_{i}$ a positive prototype $\mathbf{p}^{+}_{k_j} = \boldsymbol{\rho}^{(i)}_{\sigma_{i}(j)}$.
Each selected stream is then classified among the $N$ selected prototypes of the frame: its own, those of the other streams in its group, and those of the opposite group.
Let $\varphi_{k}$ be the angle between $\mathbf{r}_{k}$ and $\mathbf{p}^{+}_{k}$, and $\mathcal{N}_{k}$ the $N-1$ remaining prototypes.
We define the logits
\[
\eta^{+}_{k} = s\cos(\varphi_{k} + \beta),
\qquad
\eta_{k}(\mathbf{p}) = s\cos(\mathbf{r}_{k}, \mathbf{p}),
\]
and the per-stream loss
\[
\ell_{k} = -\log \frac{e^{\eta^{+}_{k}}}{e^{\eta^{+}_{k}} + \sum_{\mathbf{p} \in \mathcal{N}_{k}} e^{\eta_{k}(\mathbf{p})}}.
\]
The angular loss averages over the selected streams of a frame, $\ell_{\text{ang}} = \frac{1}{N} \sum_{k \in \mathcal{G}_{1} \cup \mathcal{G}_{2}} \ell_{k}$, and sums over the masked frames of each mask and averages over masks, as $\mathcal L_{\text{remix}}$ does:
\[
\mathcal{L}_{\text{ang}} = \frac{1}{|\mathcal M|}\sum_{\mathbf m\in\mathcal M} \sum_{t=1}^{T}(1-m_t)\,\ell_{\text{ang},t},
\]
where $\ell_{\text{ang},t}$ is $\ell_{\text{ang}}$ at frame $t$.
The teacher prototypes receive no gradient. The pretraining loss of an ArcFace variant is
\[
\mathcal{L} = \mathcal{L}_{\text{remix}} + \lambda(u)\, \mathcal{L}_{\text{ang}},
\]
where $u$ is the update index and
\[
\lambda(u) = \lambda_{\max}\min\!\big(1,\, u/10^{4}\big),
\]
with scale $s{=}16$ and margin $\beta{=}0.1$. We use $\lambda_{\max}{=}1$ in all ArcFace variants, and set $\lambda_{\max}{=}0$ for MixIT-only variants, including Mocktail2Vec-M and Mocktail2Vec-MS.
Both terms are summed over masked frames, so $\lambda$ keeps the same meaning regardless of how many frames are masked in a batch.

\onecolumn
\clearpage
\section{Complete Ablation Results}
\label{app:ablations}
\begin{table}[h]
\centering
\caption{\textbf{Effect of speaker distribution, angular-margin loss and student-side noise.}
The M distribution uses four or five speakers and the MS distribution one to five. Rows labeled + Noise use student-side noise augmentation.
MS-ASR uses a fine-tuned encoder. All other tasks use frozen encoders.
SI-SDRi is in dB. DER, STOI, mAP, WER, cpWER and EER are percentages. ASV is a single-speaker task (VoxCeleb1).
Bold marks results that improve on all base-size baselines in \cref{tab:main,tab:msasr} or, for SD, match the best of them.
An asterisk marks the best reported variant in each column.}
\label{tab:ablations}
\begingroup
\fontsize{8.5}{10.5}\selectfont
\setlength{\tabcolsep}{3pt}
\renewcommand{\arraystretch}{1.06}
\newcommand{\bestmark}{\rlap{\textsuperscript{*}}}

\begin{tabularx}{\textwidth}{@{}Y*{7}{c}@{}}
\toprule
 & \bfseries SD & \bfseries SS
 & \multicolumn{2}{c}{\bfseries SE}
 & \multicolumn{2}{c}{\bfseries MS-ASR (LM)}
 & \bfseries ASV \\
\cmidrule(lr){2-2}\cmidrule(lr){3-3}\cmidrule(lr){4-5}\cmidrule(lr){6-7}\cmidrule(l){8-8}
\thead{Pretraining variant}
 & \thead{DER$\downarrow$} & \thead{SI-SDRi$\uparrow$}
 & \thead{PESQ$\uparrow$} & \thead{STOI$\uparrow$}
 & \thead{Dev cpWER$\downarrow$} & \thead{Test cpWER$\downarrow$}
 & \thead{EER$\downarrow$} \\
\midrule
M ArcFace + Noise
 & \textbf{1.77} & 11.48\bestmark & 2.61 & 94.24\bestmark & \textbf{11.83} & \textbf{11.99} & 5.40 \\
\textbf{M MixIT + Noise (Mocktail2Vec-M)}
 & \textbf{1.89} & 11.16 & 2.58 & 94.06 & \textbf{9.22} & \textbf{9.68} & 5.10 \\
M ArcFace
 & 2.45 & 11.35 & 2.54 & 93.88 & 13.69 & 13.72 & 5.72 \\
M MixIT
 & 2.44 & 11.33 & 2.58 & 93.88 & \textbf{8.88} & \textbf{9.25} & 5.55 \\
MS ArcFace
 & 2.45 & 11.15 & 2.58 & 93.96 & \textbf{7.42\bestmark} & \textbf{7.68} & 5.27 \\
MS MixIT
 & 2.49 & 11.06 & 2.58 & 94.00 & \textbf{7.44} & \textbf{7.66\bestmark} & 5.45 \\
MS ArcFace + Noise
 & \textbf{1.54\bestmark} & 11.16 & 2.62\bestmark & 94.09 & \textbf{9.56} & \textbf{9.81} & 5.07\bestmark \\
\textbf{MS MixIT + Noise (Mocktail2Vec-MS)}
 & \textbf{1.59} & 11.17 & 2.59 & 94.04 & \textbf{8.36} & \textbf{8.58} & 5.17 \\
\bottomrule
\end{tabularx}

\par\vspace{5pt}

\begin{tabularx}{\textwidth}{@{}Y*{7}{c}@{}}
\toprule
 & \multicolumn{2}{c}{\bfseries TSE}
 & \multicolumn{2}{c}{\bfseries PSE}
 & \bfseries PVAD
 & \multicolumn{2}{c}{\bfseries TS-ASR} \\
\cmidrule(lr){2-3}\cmidrule(lr){4-5}\cmidrule(lr){6-6}\cmidrule(l){7-8}
\thead{Pretraining variant}
 & \thead{SI-SDRi$\uparrow$} & \thead{STOI$\uparrow$}
 & \thead{SI-SDRi$\uparrow$} & \thead{STOI$\uparrow$}
 & \thead{mAP$\uparrow$} & \thead{Greedy$\downarrow$} & \thead{LM$\downarrow$} \\
\midrule
M ArcFace + Noise
 & 11.94 & 90.81 & \textbf{12.76\bestmark} & \textbf{88.02\bestmark}
 & \textbf{97.17} & \textbf{17.70} & 18.06 \\
\textbf{M MixIT + Noise (Mocktail2Vec-M)}
 & 12.01\bestmark & 90.92\bestmark & \textbf{12.74} & \textbf{87.97}
 & \textbf{97.66} & \textbf{18.13} & 18.20 \\
M ArcFace
 & 11.81 & 90.73 & \textbf{12.23} & \textbf{86.86}
 & \textbf{97.80} & \textbf{16.44} & 17.41 \\
M MixIT
 & 11.77 & 90.69 & \textbf{12.39} & \textbf{87.16}
 & \textbf{97.70} & \textbf{16.99} & \textbf{13.62\bestmark} \\
MS ArcFace
 & 11.59 & 90.44 & \textbf{12.19} & \textbf{86.79}
 & \textbf{97.60} & \textbf{13.85\bestmark} & \textbf{14.74} \\
MS MixIT
 & 11.54 & 90.35 & \textbf{12.02} & \textbf{86.60}
 & 97.00 & \textbf{14.68} & \textbf{15.19} \\
MS ArcFace + Noise
 & 11.90 & 90.73 & \textbf{12.52} & \textbf{87.68}
 & \textbf{98.38\bestmark} & \textbf{15.10} & \textbf{16.34} \\
\textbf{MS MixIT + Noise (Mocktail2Vec-MS)}
 & 11.77 & 90.46 & \textbf{12.46} & \textbf{87.64}
 & \textbf{97.74} & \textbf{15.26} & \textbf{15.86} \\
\bottomrule
\end{tabularx}
\endgroup
\end{table}
\end{document}

%% file: fig_body.tex
\colorlet{mdvTeach}{blue!8}
\colorlet{mdvStud}{orange!10}
\colorlet{mdvLoss}{red!8}
\begin{tikzpicture}[
  font=\small, >={Stealth[length=2mm,width=1.4mm]}, line width=0.6pt,
  sig/.style={draw,rounded corners=2pt,minimum width=9mm,minimum height=6mm,fill=white},
  blk/.style={draw,rounded corners=3pt,minimum height=9mm,align=center,inner sep=4pt},
  tgt/.style={draw,rounded corners=2pt,minimum width=9mm,minimum height=6mm,fill=green!8},
  str/.style={draw,rounded corners=1.5pt,minimum width=7mm,minimum height=4.5mm,inner sep=1pt,fill=white,font=\footnotesize},
  flow/.style={->},
  lab/.style={font=\footnotesize,align=center}
]
\node[sig] (x1) at (0,2.6) {$x_1$};
\node[sig] (x2) at (0,0.9) {$x_2$};
\node[lab,anchor=south] at (x1.north) {mixtures};
\node[blk,fill=mdvTeach,minimum width=30mm,minimum height=8mm] (teach1) at (3.6,2.6)
  {\textbf{EMA teacher} {\footnotesize(unmasked)}};
\node[blk,fill=mdvTeach,minimum width=30mm,minimum height=8mm] (teach2) at (3.6,0.9)
  {\textbf{EMA teacher} {\footnotesize(unmasked)}};
\node[tgt] (y1) at (7.4,2.6) {$\mathbf{y}_1$};
\node[tgt] (y2) at (7.4,0.9) {$\mathbf{y}_2$};
\draw[flow] (x1) -- (teach1);
\draw[flow] (x2) -- (teach2);
\draw[flow] (teach1) -- (y1);
\draw[flow] (teach2) -- (y2);
\node[lab,anchor=south] at (y1.north) {targets};

\coordinate (lk) at (3.6,1.75);
\draw (teach1.south) -- ($(lk)+(0,0.26)$);
\draw ($(lk)+(0,-0.17)$) -- (teach2.north);
\begin{scope}[shift={(lk)}]
  \draw[line width=0.7pt] (-0.10,0) -- (-0.10,0.12) arc[start angle=180,end angle=0,radius=0.10] -- (0.10,0);
  \filldraw[fill=white,line width=0.6pt,rounded corners=0.4pt] (-0.15,-0.15) rectangle (0.15,0.03);
  \fill (0,-0.06) circle (0.025);
\end{scope}
\node[lab,anchor=east] at ($(lk)+(-0.25,0)$) {same weights};

\node[circle,draw,inner sep=1pt] (sum) at (0,-0.9) {$+$};
\draw[flow] (x2) -- (sum);
\draw[flow] (x1.west) -- ++(-0.45,0) |- (sum.west);
\node[lab,anchor=north east] at ([xshift=2mm]sum.south) {$x_M{=}x_1{+}x_2$};

\node[blk,fill=mdvStud] (cnn)  at (1.4,-0.9) {CNN};
\node[blk,fill=mdvStud] (mask) at (3.2,-0.9) {mask $\mathbf m$};
\node[blk,fill=mdvStud,minimum width=19mm] (trf) at (5.5,-0.9) {Transformer};
\node[blk,fill=white] (dec) at (8.0,-0.9) {decoder};
\draw[flow] (sum) -- (cnn);
\draw[flow] (cnn) -- (mask);
\draw[flow] (mask) -- (trf);
\draw[flow] (trf) -- (dec);
\begin{scope}[on background layer]
  \node[draw,dashed,rounded corners=4pt,inner sep=2.5mm,fit=(cnn)(mask)(trf)] (enc) {};
\end{scope}
\node[lab,anchor=north] at (enc.south) {\textbf{student encoder} (kept after pretraining)};

\coordinate (ej) at (3.6,0.05);
\draw[->,dashed] (ej |- enc.north) -- (ej |- teach2.south);
\node[lab,anchor=west] at ($(ej)+(0.08,0)$) {EMA};

\foreach \i/\y in {1/0.10,2/-0.40,3/-0.90,4/-1.40,5/-1.90}{
  \node[str] (s\i) at (9.65,\y) {$\mathbf{s}_\i$};
  \draw[->,line width=0.45pt] (dec.east) -- (s\i.west);
}

\node[tgt] (h1) at (11.3,-0.15) {$\widehat{\mathbf{y}}_1$};
\node[tgt] (h2) at (11.3,-1.65) {$\widehat{\mathbf{y}}_2$};
\draw[line width=0.45pt] (s1.east) -- (h1.west);
\draw[line width=0.45pt] (s3.east) -- (h1.west);
\draw[line width=0.45pt] (s2.east) -- (h2.west);
\draw[line width=0.45pt] (s4.east) -- (h2.west);
\draw[line width=0.45pt] (s5.east) -- (h2.west);
\node[lab,anchor=north] at ($(s5.south)!0.5!(h2.south)+(0,-0.05)$) {summed by best\\assignment $A$};

\node[blk,fill=mdvLoss,text width=44mm,minimum height=52mm] (loss) at (14.85,0.35)
  {\textbf{stream remixing\\loss}\\[6pt]
   \mbox{$\displaystyle\frac{1}{|\mathcal M|}\sum_{\mathbf m\in\mathcal{M}}\sum_{t}(1{-}m_t)$}\\[2pt]\mbox{$\displaystyle\min_{A}\sum_{i=1}^{2}\big\|\widehat{\mathbf y}_{i,t} - \mathbf y_{i,t}\big\|^2$}};
\foreach \n in {y1,y2,h1,h2}{ \draw[flow] (\n.east) -- (\n -| loss.west); }
\end{tikzpicture}